\documentclass[11pt]{article}
\usepackage[T1]{fontenc}
\usepackage{lmodern,microtype,amsmath,amssymb,graphicx,booktabs,tabularx}
\usepackage[a4paper,margin=23mm]{geometry}
\usepackage[numbers,sort&compress]{natbib}
\usepackage[hidelinks]{hyperref}
\usepackage[font=small,labelfont=bf]{caption}
\usepackage{subcaption}
\newcommand{\N}{\mathcal N}
\newcommand{\um}{\ensuremath{\,\mu\mathrm{m}}}
\newcommand{\fig}[1]{\includegraphics[width=\linewidth]{figures/#1.pdf}}
\hypersetup{pdftitle={When good fits give misleading forecasts in sequential inverse elasticity},pdfauthor={\'I\~nigo Cirauqui-Viloria}}
\title{\bfseries When good fits give misleading forecasts in sequential inverse elasticity}
\author{\'I\~nigo Cirauqui-Viloria\\
  \small Universidad de Zaragoza, Pedro Cerbuna 12, 50009 Zaragoza, Spain\\
  \small Correspondence: \href{mailto:icirauqui@gmail.com}{icirauqui@gmail.com}\\
  \small \href{https://orcid.org/0000-0003-1773-1937}{ORCID 0000-0003-1773-1937}}
\date{}
\begin{document}
\maketitle
\begin{abstract}
Can displacements measured on part of a structure predict how an unobserved region will move under a new load? We forecast mean displacement over a hidden region under two test loads using sequential finite-element inference. The method compresses the displacement likelihood, propagates shared mechanical model errors into the forecast and estimates the effect of refining the posterior on the requested displacement.

A camera conversion error can preserve visible motion in camera units while changing the physical forecast. On 40 simulated tubes, scale error changed the mean normalized visible residual from 0.999 to 1.004 and reduced uncalibrated coverage from 88.8\% to zero. A simulated independent scale reading recovered 86.3\% on a numerical recheck. On 48 simulated cantilever plates, isolated scale error used camera gains of 1.40 or $1/1.40$. Before interval calibration, marginal coverage was zero when the forecast assumed nominal scale and 92.7\% with a simulated independent reading. The plate residual shifted modestly, but its paired confidence interval crossed the prespecified equivalence margin. Full finite-element solutions on tubes also verified distinct stiffness fields with similar visible measurement laws and different hidden responses, giving fixed-design risk bounds.

On high-contrast tubes, adaptive refinement matched the mean forecast score of full variational inference with lower final fitting latency and lower interval coverage. On nominal plates, Laplace was faster and obtained better coverage than the transferred adaptive rule. These results separate improvements that can be obtained by refining the calculation from those that require a new physical measurement.
\end{abstract}


\section{Introduction}
Suppose an engineer tracks part of an elastic structure while applying a series of loads. The visible surface moves in response to the stiffness of the whole body. The engineer may want to predict motion on the hidden surface under a new load or infer which regions of the body are soft. These objectives can differ sharply. An acceptable hidden displacement prediction can arise from several plausible stiffness fields. Conversely, two fields that fit the visible displacements can predict different motion under the next load.

Forecast reliability depends on three distinct questions. First, does the measurement law constrain the forecast in physical units? A camera measures motion in its own coordinates. An unknown metric conversion can compensate for a change in modulus and preserve the visible measurements when the applied forces are fixed. Second, do the visible and hidden predictions share mechanical errors, for example from an inaccurate thickness? Third, does the posterior approximation propagate the nonlinear dependence on stiffness well enough for the requested forecast? Each question points to a different response.

\begin{figure}[tbp]\centering\fig{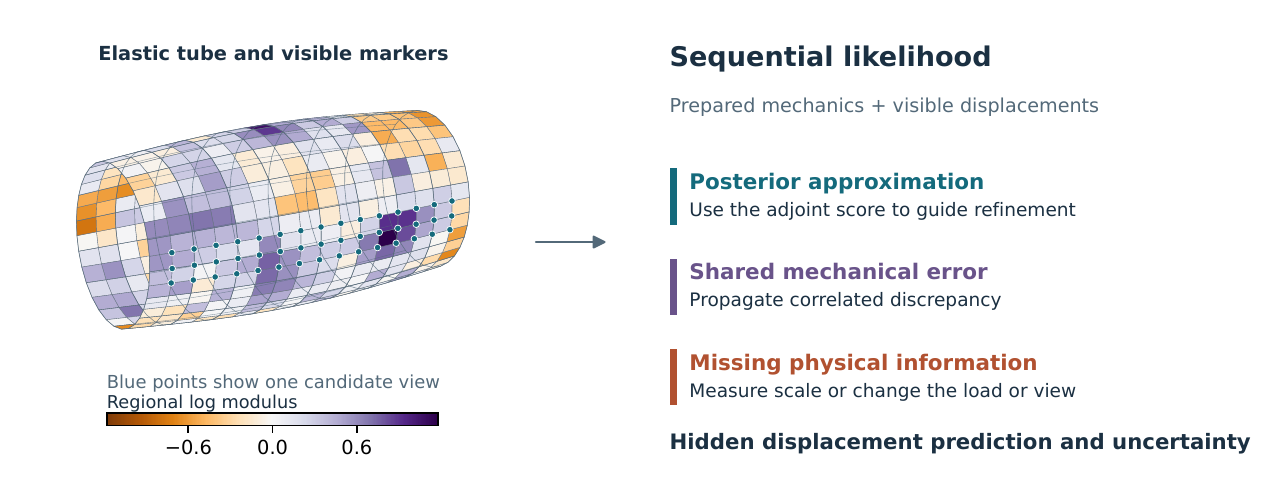}
\caption{Sequential inverse elasticity. The tube rendering uses a representative simulated finite-element mesh. A measurement packet records a load, a visible subset of the surface and displacement uncertainty. The method accumulates a likelihood for heterogeneous stiffness and shared error. It then evaluates whether posterior refinement or an additional physical observation can improve a requested hidden forecast. The decision branches summarize separately evaluated components.}
\label{fig:framework}
\end{figure}

We develop a sequential procedure that targets these questions separately (Fig.~\ref{fig:framework}). It retains the finite-dimensional likelihood to permit a change of posterior approximation without replaying the sequence, transports inferred mechanical error to the unseen displacement, and tests the physical information available to the forecast. The distinctive contribution is an intervention test that separates computational refinement from scale metrology on the same observation streams. A scale transformation predicts which information is missing before any fit is run. Separate controlled tube and cantilever experiments then quantify its consequences and the cost of adding an imperfect scale reading. Verified full finite-element alternatives establish a second, design-specific limit at fixed metrology.

Non-uniqueness of elastic modulus recovery from displacement or strain fields has been established under displacement boundary conditions \citep{barbone2002}. In cantilever bending, calibrated optical data and known loads have also supported fitting a homogeneous modulus against measured displacements \citep{nunes2009}. We address a different output: the reliability of a predictive distribution under a new load when the displacement conversion may be wrong. The scale law uses known forces. Its consequence is a physical forecast ambiguity even when the visible fit is adequate.

Bayesian inverse problems provide the statistical setting \citep{stuart2010}. Likelihood-informed methods identify parameter directions most constrained by data \citep{cui2014,cui2016}. Goal-oriented linear methods approximate the posterior of a specified quantity and optimize experiment designs \citep{spantini2017,attia2018}. For a nonlinear mechanical response, we instead use a goal-scaled adjoint estimate of the local variational mean correction to route computational work. This diagnostic supplies no approximation certificate against a target distribution \citep{zahm2022}. Streaming variational methods can carry an approximate posterior between updates \citep{broderick2013}. Here each fitting route uses the same accumulated likelihood.

Bayesian approximation error models errors from discretization and modelling \citep{kaipio2007}. We use this principle to transport shared errors from measurements to forecasts, then hold that transport fixed when evaluating an independent metric reading. The comparison tests whether an observed loss of coverage comes from absent metric information or from mechanical discrepancy. Earlier prepared response maps with finite material libraries provide a tubular forecast precedent \citep{cirauqui2026}. Continuous regional stiffness, new-load forecast uncertainty, the cross-geometry intervention and full-mechanics ambiguity bounds broaden the question beyond that setting.

\section{Model and sequential observations}
A measurement sequence consists of quasi-static equilibria of one structure. The unknown stiffness is shared across load steps, while the displacement state changes with the load. We take the nominal unloaded geometry, correspondence to the mesh and load patterns as inputs. Inference receives partial displacements and their measurement covariance. Its outputs are a distribution over stiffness and predictive distributions for prescribed displacements under new loads.
\subsection{Prepared heterogeneous elasticity}
For a clamped body with reference geometry, split the solid into $d$ material regions. The Young modulus in region $j$ is $E_0\exp(m_j)$, with $m=Lx$ and $x\sim\N(0,I_d)$. The matrix $L\in\mathbb R^{d\times d}$ is a normalized square root of the prior covariance. It is a function of the graph Laplacian for the material regions. Graph edges connect adjacent material cells. Tubes use axial and periodic circumferential adjacency, and plates use an open rectangular grid. This gives neighbouring log moduli correlated priors. At fixed Poisson ratio and for load $f_l\in\mathbb R^n$, the equilibrium over the $n$ free degrees of freedom is
\begin{equation}
 K(x)=K_{\rm support}+\sum_{j=1}^d \exp(m_j)K_j,\qquad
 K(x)u_l(x)=f_l.
 \label{eq:mechanics}
\end{equation}
The regional blocks $K_j\in\mathbb R^{n\times n}$ are assembled at baseline modulus $E_0$. The known support contribution is $K_{\rm support}$. The regional blocks are positive semidefinite. Boundary constraints make their positive weighted sum with the support positive definite. A Galerkin basis $V$ contains homogeneous load responses and selected directions from modulus derivatives and full-model snapshots. Set $u_l\approx Vc_l$, where $V\in\mathbb R^{n\times r}$. Then $(V^\top K(x)V)c_l=V^\top f_l$. Before measurements arrive, the prepared operator stores $V^\top K_jV$, $V^\top K_{\rm support}V$ and $V^\top f_l$. Fig.~\ref{fig:method-workflow}\subref{fig:method-prepare} shows which quantities are precomputed and reused across stiffness candidates. Each fit calls the resulting $r$-degree equilibrium instead of assembling a new full model. For the high-resolution experiments, a randomized range in the nominal elastic energy norm replaces a full snapshot Gram eigensolve. The reduced operator admits a tangent and an adjoint by differentiating equilibrium \citep{cui2016}. Operator error is checked independently of the equilibrium residual and persists even when the reduced residual is small.

\subsection{Likelihood compression and correlated forecast error}
Packet $t$ supplies $y_t\in\mathbb R^{p_t}$, measured amplitude $a_t$, load index $l_t$ and the readout $H_t\in\mathbb R^{p_t\times n}$ for $p_t$ visible displacement components. The positive definite $R_t$ describes sensor covariance conditional on persistent model and registration errors. Use this observation law:
\begin{equation}
 y_t=a_t H_t Vc_{l_t}(x)+H_tB\beta+a_t H_tD_{l_t}\gamma+\varepsilon_t,
 \qquad \varepsilon_t\sim\N(0,R_t).
 \label{eq:observation}
\end{equation}
The independently standard Gaussian coefficients $\beta$ and $\gamma$ encode persistent reference and mechanical discrepancy, with their scales absorbed into $B$ and $D_l$. The same $\gamma$ contributes to a hidden mechanical target. Independent $\varepsilon_t$ are assumed only after conditioning on the shared coefficients. A geometric registration mode belongs in a forecast only if the target retains that registration convention. A missing packet adds no likelihood.

\begin{figure}[tbp]
  \centering
  \begin{subfigure}[t]{0.38\linewidth}
    \vspace{0pt}
    \centering
    \fig{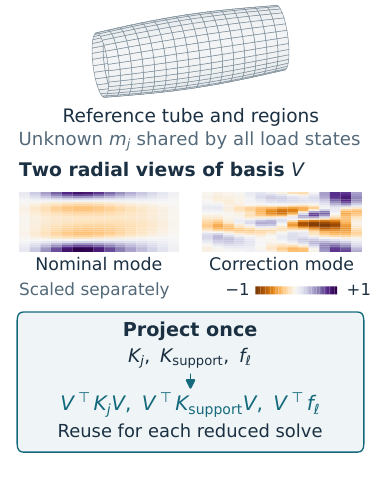}
    \caption{Reduced mechanics preparation before \mbox{measurements.}}
    \label{fig:method-prepare}
  \end{subfigure}\hfill
  \begin{subfigure}[t]{0.58\linewidth}
    \vspace{0pt}
    \centering
    \fig{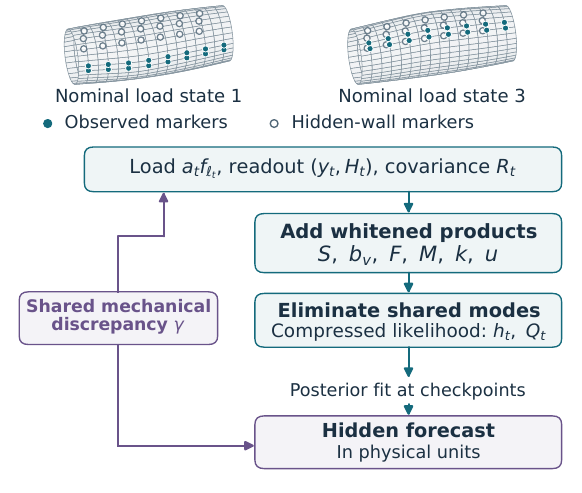}
    \caption{Sequential likelihood update and shared discrepancy at each \mbox{measurement.}}
    \label{fig:method-update}
  \end{subfigure}

  \medskip

  \begin{subfigure}[t]{\linewidth}
    \centering
    \fig{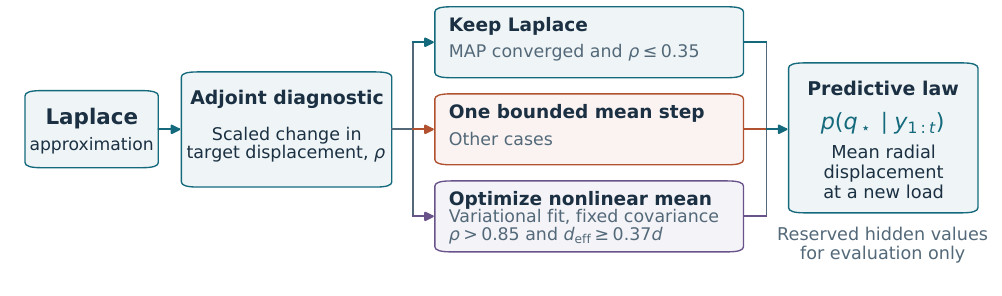}
    \caption{Forecast-directed posterior refinement at each checkpoint.}
    \label{fig:method-refine}
  \end{subfigure}
  \caption{From prepared mechanics to a sequential forecast. The reference mesh shows the regional partition. The two basis maps show radial components at the archived marker grid, scaled separately. The nominal load states show reduced displacements magnified by \(150\), with a subset of the readout markers and the hidden markers shown through the tube. Sensor errors are independent across packets conditional on shared modes. Registration affects the observations for this physical target, while mechanical discrepancy contributes to both observations and forecast. The staged rule uses \(\rho=\max_j\rho_j\) and effective likelihood dimension \(d_{\mathrm{eff}}\). If the MAP fit fails, it takes a bounded step unless both conditions for variational mean optimization are met.}
  \label{fig:method-workflow}
\end{figure}

Fig.~\ref{fig:method-workflow}\subref{fig:method-update} shows which statistics each packet updates and how shared mechanical discrepancy enters the hidden forecast. Write $c$ for the concatenated reduced responses across $n_{\ell}$ templates. Conceptually stack the linear designs for $c$ and $\eta=(\beta,\gamma)$ as $A$ and $Z$, and the measurements as $v$, after whitening each packet with $R_t^{-1/2}$. Hence $A\in\mathbb R^{p\times(n_{\ell}r)}$ and $Z\in\mathbb R^{p\times b}$ for $p$ accumulated scalar components and $b$ shared modes. The Schur complement after eliminating the shared modes gives
\begin{equation}
 \log p(y_{1:t}\mid x)=h^\top c(x)-\tfrac12 c(x)^\top Qc(x)+\text{constant},
 \quad Q=A^\top A-A^\top Z(I+Z^\top Z)^{-1}Z^\top A.
 \label{eq:quadratic}
\end{equation}
The score is $h=A^\top v-A^\top Z(I+Z^\top Z)^{-1}Z^\top v$. For a latent target $\tau=Pc+T\eta$, the posterior forecast uses the same inferred $\eta$ as the observations. In particular the conditional mean is affine in $c$ with readout $G=P-T(I+Z^\top Z)^{-1}Z^\top A$. The predictive variance sums the conditional shared-error variance and the variance of that mean across material draws. This couples the forecast to the observed discrepancy without treating camera uncertainty as mechanical motion. The block Gram, cross-products and scalar whitened energy are additive. This gives memory independent of sequence length for fixed load and nuisance bases. Dense posterior computations still grow with the material dimension, load bank and reduced rank. Enlarging the discrepancy dictionary increases both stored cross-products and the cost of marginalization. The supplement derives the conditional target covariance and the determinant terms needed to compare discrepancy scales.

The discrepancy models are a six-mode mechanics dictionary, a paired-model extension and a discrete scale mixture. The dictionary uses thickness, support and mesh perturbations from the nominal model. The extension compresses the joint second moment of 16 independent paired simulations across all loads and target rows. It adds ten modes to the original dictionary. The mixture uses three common scales of the enlarged basis. Each branch retains its Gaussian sufficient statistics. Branch weights use Laplace marginal likelihood, with both the nuisance normalization and the material Occam factor. A decrease in observation residual does not alone establish a predictive or material benefit.

\section{Computational and physical decisions}
\subsection{A target-scaled posterior adjoint check}
At each checkpoint, we ask whether refining the posterior would materially change the hidden displacement forecast. We estimate the change from a local update to the posterior mean and express it in units of the forecast standard deviation due to material uncertainty. The Laplace fit uses only local derivatives. A nonlinear forward response can bias its forecasts even after convergence. At the maximum a posteriori estimate (MAP) $x_0$, let $c_0=c(x_0)$, $J=c'(x_0)$, and $\Sigma=(I+J^\top QJ)^{-1}=SS^\top$. Draws from the Laplace approximation $q_0$ are $x=x_0+Sz$ with $z\sim\N(0,I_d)$. Replacing $c(x)$ by $c_{\rm lin}(x)=c_0+J(x-x_0)$ gives a Gaussian posterior with covariance $\Sigma$. The change in log likelihood from the nonlinear remainder $e=c-c_{\rm lin}$ is
\begin{equation}
 \ell(x)-\ell_{\rm lin}(x)
 = e^\top(h-Qc_{\rm lin})-\tfrac12 e^\top Qe.
 \label{eq:defect}
\end{equation}
This identity avoids subtracting two large log likelihood values. An antithetic probe set estimates the response and adjoint remainders. In particular $g=\mathbb E_{q_0}[\nabla_x\log p(x,y)]$ is the gradient of the fixed-covariance Gaussian variational objective with respect to its mean. The tangent part is integrated analytically. Thus $\Sigma g$ is the local covariance-preconditioned step, which we can limit to one posterior standard deviation in the Mahalanobis norm. For a requested target $q_j$, the first-order effect in normalized units is
\begin{equation}
 \rho_j=\frac{|G_j J\Sigma g|}{\sqrt{G_j J\Sigma J^\top G_j^\top}},
 \label{eq:goal-score}
\end{equation}
where $G_j$ reads out the conditional forecast from reduced mechanics and includes the derivative of the nuisance transport. For multiple targets we use the largest value. A numerical floor prevents division by zero. This denominator is the material contribution associated with the conditional target mean. A finite-probe log-ratio variance, normalized importance effective sample size and direct target remainder are supplementary indicators. These diagnostics can expose local defects without hidden values. They cannot bound approximation error under unseen posterior modes or identify misspecified physics.

Fig.~\ref{fig:method-workflow}\subref{fig:method-refine} shows how the estimated change in the target displacement guides the choice of posterior refinement. The adaptive rule initializes each Laplace fit from the preceding material estimate. For small defects it retains the fit. Above 0.35 it takes one bounded mean step, while above 0.85 it optimizes a nonlinear variational mean at fixed covariance if the effective likelihood dimension reaches $0.37d$. These thresholds were set using development cases. A separate numerical branch treats failed MAP termination, with all finite forecasts retained in scoring. We compare fixed Laplace, conditional variational inference (VI), an always-step rule, mean-only VI and all-coordinate VI in the local information frame. The all-coordinate Gaussian optimizes diagonal scales in this frame at 64 regions. It can adjust both the means and the marginal scales in that frame. Hamiltonian Monte Carlo (HMC) references use independently initialized preconditioned chains and explicit adequacy gates.

A separate resolution approach selects a rank-limited nonlinear frame using prior-whitened observed curvature and, optionally, the goal directions. The inactive response is linearized while its prior uncertainty remains in the likelihood and target. Integrating this complement is exact for an affine forward model at any rank. The nonlinear approximation relies on the inactive Taylor remainder. Refreshing the expansion point and expanding the active frame can reduce this error at an additional cost.

\subsection{Information, model error and acquisition}
Let $\mathcal I=J^\top QJ$ be the local information in prior coordinates. Its eigenvalues $\lambda_i$ give the effective likelihood dimension $\sum_i\lambda_i/(1+\lambda_i)$. This is a continuous measure of local information, with a full unit for a well-constrained direction in the large-information limit. It need not increase in proportion to the number of material cells. Marginalizing the shared modes reduces the information for the same observation rows by the positive semidefinite Schur term $J^\top A^\top Z(I+Z^\top Z)^{-1}Z^\top AJ$. Identifying which physical source generated a residual requires excitation information outside the overlapping material and nuisance subspaces. Prediction uncertainty also depends on the goal orientation relative to those subspaces.

Let $s>0$ map physical displacements into camera units and let $T_l$ be the mechanical readout for a forecast load. On a fixed independently surveyed geometry with fixed thickness, homogeneous Dirichlet supports and known absolute forces, $K_{
m support}=0$ after eliminating the constrained degrees of freedom. Multiplying all Young moduli by $e^a$ multiplies the stiffness matrix by $e^a$ and divides each physical displacement $u_l$ by $e^a$. Consequently
\begin{equation}
 sH_tu_l(m)=(se^a)H_tu_l(m+a\mathbf 1),\qquad
 T_lu_l(m+a\mathbf 1)=e^{-a}T_lu_l(m).
 \label{eq:scale}
\end{equation}
Here the domain and applied loads are identical across the transformation. With fixed measurement errors in camera units the likelihood is invariant. In contrast, jointly scaling the force and modulus leaves the physical displacement unchanged. An independently known physical spring or a prescribed nonzero displacement may break the camera-scale symmetry. Priors can weight equivalent parameter combinations differently. The visible likelihood still cannot distinguish them by itself. When $H_t$ or the applied force depends on a metric geometry estimate, those quantities must be accounted for in the measurement law.

The two scale interventions use the same physical principle. In the tube experiment an independent log-scale reading converts packets, noise and reference modes to physical units. A small residual gain error is marginalized as an observation-only mode. In the plates we fit an apparent log modulus $m-\log(s)\mathbf 1$ and shared discrepancy in camera units. The same posterior draws then give physical forecasts through division by $s$. An independent Gaussian log-scale observation with a flat log-scale prior supplies that conversion and its uncertainty. With no reading the forecast assumes $s=1$. This makes the plate comparison a change of metric information only. The model, fit and visible residual are identical between its two readout arms within a regime.

At fixed metrology, changing the view or the load can reduce spatial ambiguity. In the local joint Gaussian model the reduction in target variance for action $a$ is $\operatorname{tr}(C_{qa}S_a^{-1}C_{aq})$, where $S_a$ includes sensor uncertainty and $C_{qa}$ is the target--measurement cross-covariance \citep{attia2018}. Additional views and loads in the same scale-invariant measurement law preserve Eq.~\eqref{eq:scale}. The experiments here prescribe the measurements to isolate forecast refinement and metrology.

We use independent split calibration for two target loads per geometry. We calibrate a joint tube band on an exchangeable mixture and separately assess marginal and joint plate bands within each prescribed regime. Finite-sample control applies to the prespecified exchangeable case mixture when its assumptions hold, while conditional coverage on a new failure mechanism is empirical \citep{barber2021limits}. Explicit metrology changes the statistical information. Calibration changes only the band.

\section{Experimental programme}
\subsection{Does a good visible fit imply a reliable physical forecast?}
\begin{figure}[tbp]
  \centering
  \begin{subfigure}[t]{.49\linewidth}\vspace{0pt}\centering
    \fig{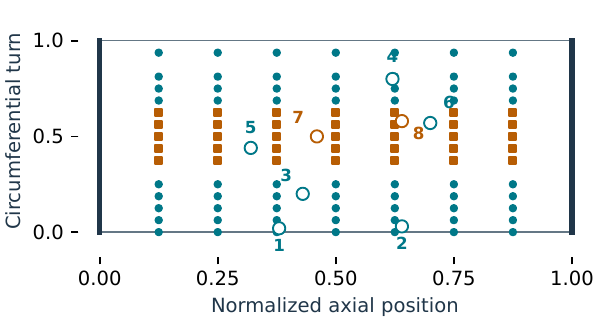}
    \caption{Unrolled tubular surface.}\label{fig:pem-tube-design}
  \end{subfigure}\hfill
  \begin{subfigure}[t]{.49\linewidth}\vspace{0pt}\centering
    \fig{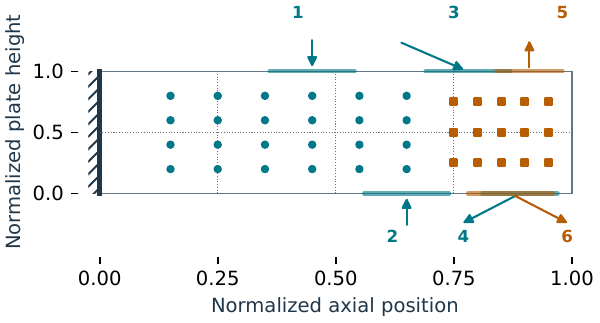}
    \caption{Plane-stress cantilever.}\label{fig:pem-plate-design}
  \end{subfigure}

  \medskip

  \begin{subfigure}[t]{.49\linewidth}\vspace{0pt}\centering
    \fig{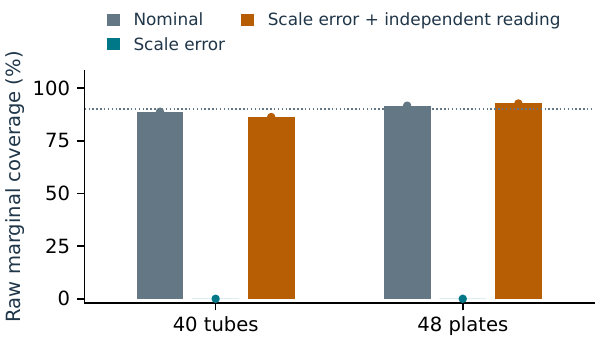}
    \caption{Raw coverage with and without metrology.}\label{fig:pem-scale-coverage}
  \end{subfigure}\hfill
  \begin{subfigure}[t]{.49\linewidth}\vspace{0pt}\centering
    \fig{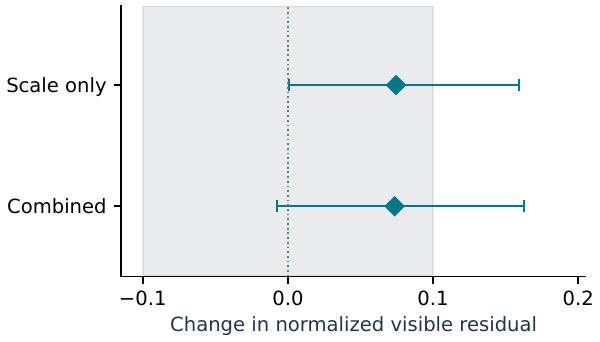}
    \caption{Paired visible residual changes on plates.}\label{fig:pem-visible-delta}
  \end{subfigure}
  \caption{Loading, visibility and forecast reliability in the two simulated geometry families. In the design panels, dots identify candidate visible points and squares identify reserved targets. The dark end lines indicate clamps. Numbers identify radial force patch centres on the tube and traction patches on the plate. Arrows show the plate force directions schematically. Gold denotes test loads. In the coverage panel both families use the same three intervention labels. In the residual panel, each interval is a specimen-paired 95\% bootstrap interval and shading gives the predefined equivalence region.}
  \label{fig:pem-design}
\end{figure}

The tube experiment uses eight known radial force patterns on curved and straight heterogeneous tubes. Six loads can be observed from three partial views, and two loads are reserved for forecasting. The targets are mean radial displacement on the unobserved wall under each of the two loads. Three-dimensional wedge elements generate reference responses. Fig.~\ref{fig:pem-design}\subref{fig:pem-tube-design} shows the load centres and readouts. In the paired 40-tube intervention, each geometry is repeated under nominal conditions, mesh mismatch, scale error, combined error and force gain error. A separate 40-tube cohort calibrates the intervals. Besides an independent simulated scale measurement of 0.018 log-scale standard deviation, we compare nominal elasticity, shared mechanical modes, a paired simulation dictionary and a mixture of discrepancy scales. Only the metrology arm receives the scale reading.

The transfer experiment uses in-plane cantilever bending with mixed transverse and axial edge tractions (Fig.~\ref{fig:pem-design}\subref{fig:pem-plate-design}). The left end is clamped. The reference planar dimensions and nominal thickness are surveyed independently of the camera. Visible data are vertical displacements in the left and middle portions of the span. Eight packets sample four loads twice with changing masks. The two forecast targets are mean vertical displacement in a reserved tip region under two new force patterns. Between the 192-by-96 quadrilateral reference and the 20-by-10 triangular inference grid, the element family, resolution and solution basis differ. The nominal regime already includes this numerical discrepancy. The additional mechanical intervention changes the reference thickness profile and Poisson ratio. We analyse all four combinations of nominal or shifted mechanics and nominal or shifted scale on the same 48 held-out specimens. In both shifted-scale regimes, specimen gains are $1.40$ or $1/1.40$ with equal probability. Without a scale reading, forecasts assume unit gain. We simulate an independent log-scale reading at three predefined precisions and hold the discrepancy dictionary fixed. Details of the loads, finite elements, partition and predeclared evaluation gates are in the supplement.

\subsection{When is posterior refinement worth its cost?}
The tube compute evaluations use separate cohorts of 32 moderate- and 32 high-contrast specimens with 64 material regions. We fit after 8, 16 and 32 attempted observations. The nominal 48-plate cohort uses the same staged rule without retuning and fits after 2, 4 and 8 packets. Comparators share the prepared mechanics, likelihood, prior, requests and MAP initialization. Fitting times include the common MAP for each strategy and diagnostic cost for adaptation. Plate preparation, updating the likelihood statistics and forecast draws are timed separately. Full variational inference (VI) fits a Gaussian over all material coordinates with diagonal covariance in its local information basis. Always fitting the nonlinear mean keeps the Laplace covariance.

In both tests, the continuous ranked probability score (CRPS) measures forecast quality in micrometres \citep{gneiting2007}. Mean absolute error (MAE) uses posterior forecast means. We report nominal 90\% intervals, width and marginal coverage over the two goals. Joint coverage counts a geometry only if both targets lie inside their bands. Geometry-paired bootstrap samples supply 95\% intervals. Plate interval calibration uses 40 independent specimens and separate bands for each prescribed intervention. The plate gates assess residual equivalence, raw forecast recovery and practical latency--coverage trade-offs. Tube optimisation tests separately compare Bayesian approximations to ten qualified Hamiltonian Monte Carlo (HMC) fits.

\subsection{What ambiguity remains with exact mechanics?}
We estimate effective likelihood dimension across material grids with up to 512 regions. On 20 tubes we also construct pairs of materially distinct fields with joint visible Mahalanobis distance at most one under the specified masks and noise model. We verify both fields using full finite elements and compute a two-point bound on the absolute forecast risk for that design. This test fixes scale. It concerns differing spatial moduli that can explain similar observations.

The Cambridge pressure measurements and the public steel digital image correlation (DIC) frame provide separate retrospective physical checks \citep{cambridge2017,gregory2021,troeger2024plate,anton2025plate}. The steel replay successively releases visible slabs from a single loaded frame and forecasts 717 locations in its withheld central slab. Only the simulated experiments test new-load forecasts over independent heterogeneous specimens.

\section{Results}
\captionsetup[subfigure]{format=hang,justification=raggedright,singlelinecheck=false,margin={.65em,0pt}}
\subsection{Scale metrology recovers forecast reliability}
On the 40 tubes, the same shared-discrepancy model gave a mean normalized squared visible residual per component of 0.999 in the nominal regime and 1.004 under scale error. Raw marginal coverage went from 71/80 to 0/80. In the original replay, the independent simulated reading recovered 71/80. Reintegrating the same posteriors with a product quadrature gave 69/80, with the visible residuals and loss of coverage unchanged (Fig.~\ref{fig:pem-design}\subref{fig:pem-scale-coverage}). The new quadrature uses an independent quadrature for conditional discrepancy at each material draw. The supplement records the numerical change and retains the originally archived counts.

The same recheck gives CRPS 0.1051\um{} with shared discrepancy and 0.0567\um{} with the scale reading under combined tube error, with raw marginal coverage of 36.3\% and 77.5\%, respectively (Table~\ref{tab:robust}). Enlarging the discrepancy dictionary reduced the visible residual, while the scale-only forecast still had zero raw coverage. Under nominal conditions the reading increased CRPS from 0.0241 to 0.0419\um{} and width from 0.144 to 0.224\um{}. After joint interval calibration under combined error, the model with the reading covered 71/80 targets at 0.304\um{} mean width and both targets in 32/40 geometries. Shared discrepancy alone covered 80/80 at 0.862\um{} width. These results quantify the value and nominal cost of extra instrument information.

\begin{table}[!htbp]\centering\small
\caption{Tube forecasts with independent product quadrature at 32 attempted packets. Entries are CRPS in micrometres and raw marginal coverage in percent over 80 targets per regime. Only the scale-reading arm receives a simulated calibration observation.}
\label{tab:robust}
\setlength{\tabcolsep}{5pt}
\begin{tabular}{lrrrrr}
\toprule
Regime & Elasticity & Shared & Paired & Mixture & Scale reading\\
\midrule
Nominal & 0.0235 / 88.75 & 0.0241 / 88.75 & 0.0264 / 86.25 & 0.0264 / 86.25 & 0.0419 / 87.50\\
Mesh & 0.1761 / 40.00 & 0.0351 / 76.25 & 0.0335 / 82.50 & 0.0334 / 82.50 & 0.0544 / 77.50\\
Combined & 0.2894 / 22.50 & 0.1051 / 36.25 & 0.1116 / 33.75 & 0.1110 / 35.00 & 0.0567 / 77.50\\
Scale only & 0.4000 / 0.00 & 0.4110 / 0.00 & 0.4102 / 0.00 & 0.4104 / 0.00 & 0.0410 / 86.25\\
Force gain & 0.0259 / 85.00 & 0.0264 / 87.50 & 0.0283 / 85.00 & 0.0283 / 83.75 & 0.0480 / 81.25\\
\bottomrule
\end{tabular}

\end{table}

In the plate experiment the scale transformation held numerically to $5.85\times10^{-9}$\um{} over all readouts in the three cleanly repeated full finite-element cases. The largest change in either reserved target on increasing the reference mesh from 192-by-96 to 384-by-192 was 0.00361\um{} in these cases. All 48 confirmation cases met the coarser mesh screen. The observed fit difference includes the effects of noisy realizations, discretization and the apparent-modulus prior. Under scale error alone, the visible residual increased from 1.120 to 1.195. The paired difference was 0.075 with 95\% interval $[0.001,0.159]$, which crossed the upper equivalence margin of 0.10 (Fig.~\ref{fig:pem-design}\subref{fig:pem-visible-delta}). Meanwhile CRPS increased from 0.085 to 3.232\um{} and coverage fell from 88/96 to 0/96. The small change in visible fit relative to the increase in physical forecast error transferred to the plate. The data did not establish residual equivalence at the predefined precision.

\begin{table}[tbp]\centering\small
\caption{Plate forecasts at eight packets, before interval calibration. Two targets per specimen give 96 marginal outcomes. Joint coverage counts specimens with both targets covered. MAE, CRPS and interval width are in micrometres. Coverage columns are percentages. All arms use the same model with shared discrepancy. The primary scale reading has 0.018 log-scale SD.}
\label{tab:pem-raw}
\begin{tabular}{llrrrrr}
\toprule
Regime & Readout & MAE & CRPS & Marginal & Joint & Width\\
\midrule
Nominal & None & 0.126 & 0.085 & 91.7 & 85.4 & 0.461\\
Nominal & Scale & 0.190 & 0.131 & 91.7 & 89.6 & 0.752\\
Scale only & None & 3.312 & 3.232 & 0.0 & 0.0 & 0.466\\
Scale only & Scale & 0.182 & 0.127 & 92.7 & 91.7 & 0.760\\
Mechanical only & None & 0.129 & 0.088 & 86.5 & 81.2 & 0.459\\
Mechanical only & Scale & 0.197 & 0.137 & 90.6 & 87.5 & 0.764\\
Combined & None & 3.382 & 3.303 & 0.0 & 0.0 & 0.464\\
Combined & Scale & 0.191 & 0.132 & 91.7 & 87.5 & 0.767\\
\bottomrule
\end{tabular}

\end{table}

With the independent plate reading, nominal-coverage intervals recovered 89/96 targets under scale error and 88/96 under combined error (Table~\ref{tab:pem-raw}). Under combined error the CRPS reduction was 3.171\um{} (paired 95\% interval 2.517--3.876\um{}) and the coverage gain was 91.7 percentage points (84.4--97.9). Both scale-shift regimes passed the raw recovery gates. Without scale error, the reading increased CRPS by 0.046\um{} and width by 0.291\um{} in the nominal regime. A less precise 0.050 log-scale reading increased combined-regime raw coverage from 91.7\% to 97.9\% and widened the bands from 0.767 to 1.695\um{}. A more precise 0.005 reading gave lower CRPS (0.095\um{}) and narrower bands (0.493\um{}), with 82.3\% coverage. Accuracy, width and coverage therefore respond differently to instrument precision.

Under combined plate error, conditional split calibration for each target gave 97.9\% marginal coverage with the scale reading and 82.3\% without it, at widths of 0.890 and 11.041\um{}, respectively. Simultaneously calibrated intervals gave 95.8\% joint coverage with the reading at 0.912\um{} width and 81.3\% without it at 11.607\um{} width. The 46/48 joint count with the reading is for the reference execution. A replay using a different numerical backend reached 48/48 with the same calibration cases and rank. Regime labels define the calibration groups in this controlled comparison. The observed improvements should be interpreted within those groups.

\subsection{The value of refinement depends on the geometry and comparator}
\begin{figure}[tbp]
  \centering
  \captionsetup[subfigure]{margin=0pt}
  \begin{subfigure}[t]{.326\linewidth}
    \vspace{0pt}\centering
    \fig{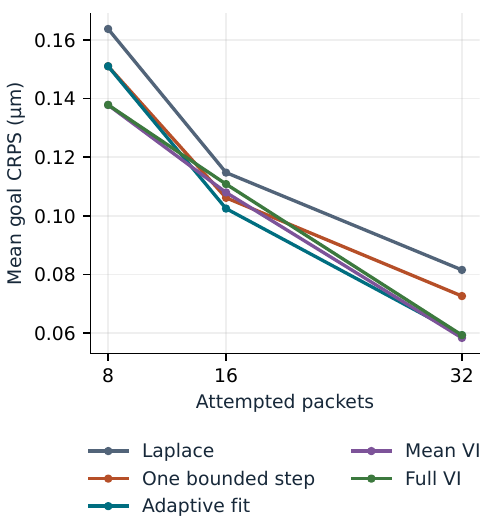}
    \caption{High-contrast forecast scores.}
    \label{fig:compute-sequence}
  \end{subfigure}\hfill
  \begin{subfigure}[t]{.326\linewidth}
    \vspace{0pt}\centering
    \fig{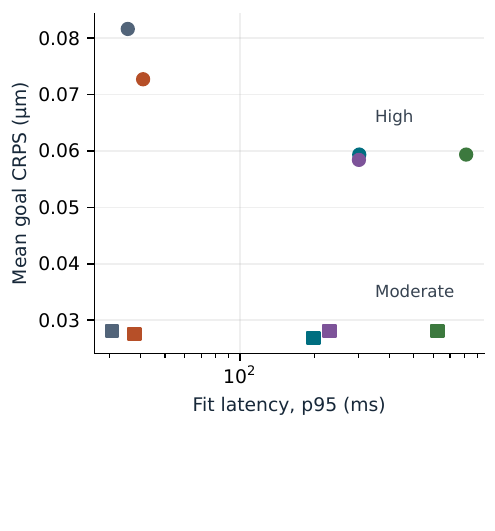}
    \caption{Final forecast score and fit latency.}
    \label{fig:compute-cost}
  \end{subfigure}\hfill
  \begin{subfigure}[t]{.326\linewidth}
    \vspace{0pt}\centering
    \fig{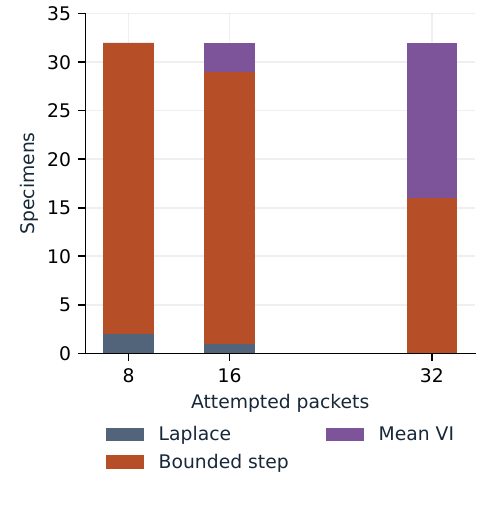}
    \caption{High-contrast refinement routes.}
    \label{fig:compute-routes}
  \end{subfigure}
  \caption{Computational allocation on independent 64-region specimens. The sequence and route counts use the same 32 high-contrast geometries. In the final comparison, circles and squares denote the high- and moderate-contrast cohorts (32 tubes each). Latency is the 95th percentile (p95) of fitting time.}
  \label{fig:compute}
\end{figure}
On moderate-contrast specimens the final Laplace and full-VI forecasts each gave 0.0281\um{} CRPS; their p95 times were 30.7 and 623 ms (Fig.~\ref{fig:compute}\subref{fig:compute-cost}). Adaptation also preserved similar scores (0.0269\um{}) but cost more than Laplace. On the independent high-contrast cohort, adaptation reduced final Laplace CRPS by 0.0222\um{} (paired 95\% interval 0.0056--0.0407\um{}). Both adaptive and full VI gave a mean score of 0.0593\um{} at p95 fit times of 302 and 813 ms, respectively. Their intervals covered 57/64 and 61/64 targets, a 6.25-percentage-point gap outside the predeclared five-point tolerance. Always fitting the nonlinear mean obtained 0.0584\um{} and 95.3\% coverage at 301 ms p95. Summing fit times at 8, 16 and 32 attempts, adaptive fitting averaged 200 ms, compared with 484 ms for always fitting the mean and 1450 ms for full VI. The gain therefore depends on the checkpoint and coverage requirement (Fig.~\ref{fig:compute}\subref{fig:compute-sequence} and \subref{fig:compute-routes}). Material RMSE slightly increased versus Laplace (0.451 versus 0.445), despite improved goal scores.

All ten requested high-contrast HMC reference runs passed the diagnostic gates. The mean Euclidean difference between the two-target posterior mean vectors was 0.164\um{} for Laplace, 0.061\um{} for adaptive fitting, 0.015\um{} for always fitting the nonlinear mean, and 0.004\um{} for full VI. Agreement with HMC and score versus evaluator truth are different endpoints. The bounded step improved on Laplace at lower cost than full nonlinear estimation. Fixed-covariance mean optimization was valuable where the local mean defect was large and the observed information was substantial. Large defects early in the exposed high-contrast pilot were poor predictors of improvement over Laplace. The refinement rule should therefore be interpreted within the tested scope.

\paragraph{Device execution}
Over eight high-contrast cases, device-resident float64 variational objectives reduced median end-to-end sequence time from 380 to 281 ms (CPU MAP and forecast included). The largest checkpoint goal change was below $5\times10^{-6}$\um{} and both backends converged at all 24 checkpoints. Float32 reduced the median to 242 ms but converged at 19/24. These tests support the qualified float64 route on the specified workstation.

\begin{table}[tbp]\centering\small
\caption{Nominal plate forecasts after eight packets and fitting cost over three checkpoints. MAE and CRPS are in micrometres and marginal coverage is in percent. Timing is in milliseconds. All 576 fits in the reference execution converged for the 48 specimens, four strategies and three checkpoints.}
\label{tab:pem-compute}
\begin{tabular}{lrrrrr}
\toprule
Method & MAE & CRPS & Coverage & Final p95 & Cumulative\\
\midrule
Laplace & 0.126 & 0.085 & 91.7 & 5.8 & 11.4\\
Always mean VI & 0.124 & 0.087 & 88.5 & 25.2 & 48.9\\
Full VI & 0.124 & 0.086 & 87.5 & 18.5 & 36.4\\
Adaptive & 0.125 & 0.088 & 83.3 & 7.4 & 16.4\\
\bottomrule
\end{tabular}

\end{table}
On nominal plates, mean preparation was 10.0 ms per geometry. At the final checkpoint, accumulation took about 0.4 ms and forecasts took 8--9 ms. Adaptive fitting reduced final p95 fit time by about 60\% relative to full VI, with mean CRPS 0.088 versus 0.086\um{} (paired difference 0.002, 95\% interval $[-0.003,0.006]$\um{}). In the reference execution, adaptive and full VI covered 80 and 84 of 96 targets, respectively. The 4.17-point loss met the prespecified five-point margin. The independent replay reported 79 and 84, a 5.21-point loss just outside the margin. The coverage verdict therefore depends on the numerical route. The supplement describes the controlled checks on this variation. Against always optimizing the mean, adaptive fitting reduced cumulative cost from 48.9 to 16.4 ms but missed the coverage tolerance by 0.2 points. Laplace gave 91.7\% coverage and a lower final and cumulative fitting cost in the reference execution (Table~\ref{tab:pem-compute}). It remained faster and covered more targets than the adaptive fit in the independent replay. The transferred routine used a bounded step at 113 of 144 checkpoints, optimized a mean at six and kept Laplace at 25. Route frequency alone did not indicate a useful correction.

\subsection{Numerical limits from material ambiguity}
\begin{figure}[tbp]
  \centering
  \begin{subfigure}[t]{.326\linewidth}
    \vspace{0pt}\centering
    \fig{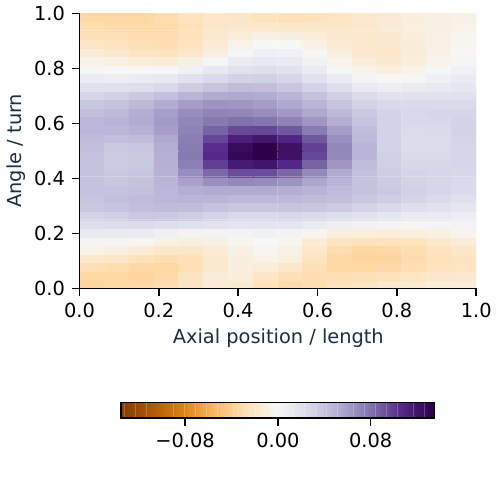}
    \caption{Difference in regional log modulus.}
    \label{fig:rivals-material}
  \end{subfigure}\hfill
  \begin{subfigure}[t]{.326\linewidth}
    \vspace{0pt}\centering
    \fig{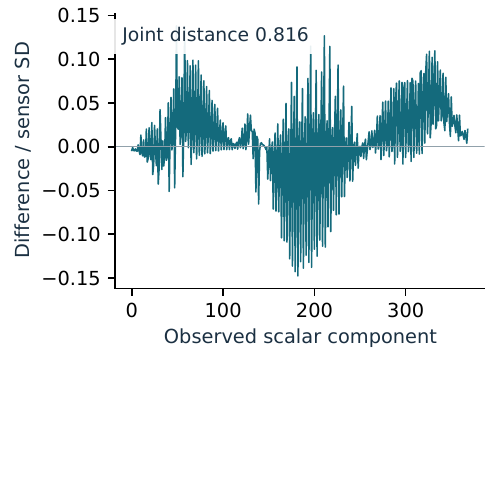}
    \caption{Visible displacement difference.}
    \label{fig:rivals-visible}
  \end{subfigure}\hfill
  \begin{subfigure}[t]{.326\linewidth}
    \vspace{0pt}\centering
    \fig{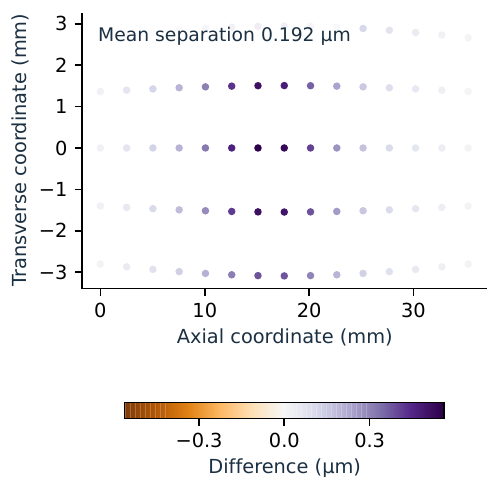}
    \caption{Hidden radial difference.}
    \label{fig:rivals-hidden}
  \end{subfigure}
  \caption{Full finite-element alternatives for the first geometry after four attempted packets. Visible components are scaled by the conditional sensor standard deviation. The joint distance uses the covariance of persistent registration errors across all rows. The hidden field uses the first held-out load. The two-point bound uses the difference in mean radial displacement.}
  \label{fig:rivals}
\end{figure}

Across 20 paired geometries with 128, 256 and 512 cells, the mean effective likelihood dimension remained between 39 and 41. A finer material grid therefore added many more parameters than locally constrained directions. Rank-limited fits illustrate the computational temptation to discard directions that affect the goal. To isolate an observational limit from such approximations, we checked candidate stiffness pairs with the full forward model. For 20 full-model cases we constructed pairs along a weak, target-sensitive direction and checked both with sparse FEM. At four and 32 attempted packets we found a pair for each geometry whose joint visible Mahalanobis distance was at most one, using the actual masks, conditional sensor covariance and persistent reference modes. Fig.~\ref{fig:rivals}\subref{fig:rivals-material} shows the material difference for the first verified pair, with its visible and hidden displacement differences in Fig.~\ref{fig:rivals}\subref{fig:rivals-visible} and \subref{fig:rivals-hidden}. Across the 20 geometries, the median two-point lower bound on worst-case absolute error for the first hidden goal was 0.0457\um{} at four packets and 0.0171\um{} at 32. Full-model relative equilibrium residuals were below $5\times10^{-13}$. These are fixed-design bounds for the verified pairs, separate from empirical forecasting errors and from the posterior probability of the pairs.

\subsection{Retrospective checks on measured displacement fields}
\begin{figure}[!tbp]
  \centering
  \begin{subfigure}[t]{.49\linewidth}
    \vspace{0pt}\centering
    \fig{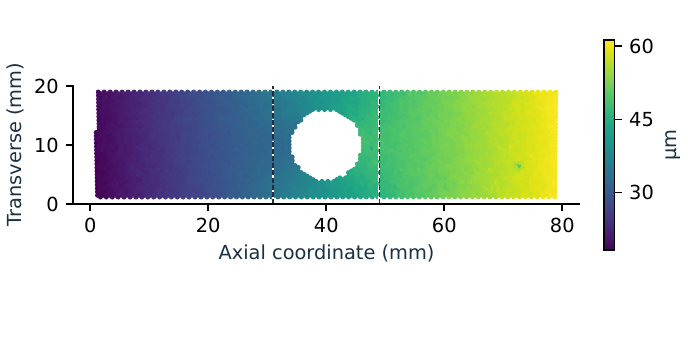}
    \caption{Measured axial field and withheld region.}
    \label{fig:plate-full}
  \end{subfigure}\hfill
  \begin{subfigure}[t]{.49\linewidth}
    \vspace{0pt}\centering
    \fig{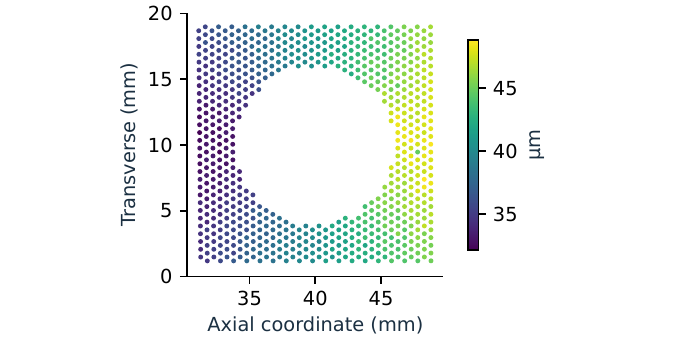}
    \caption{Measured axial field in the withheld region.}
    \label{fig:plate-measured}
  \end{subfigure}

  \medskip

  \begin{subfigure}[t]{.49\linewidth}
    \vspace{0pt}\centering
    \fig{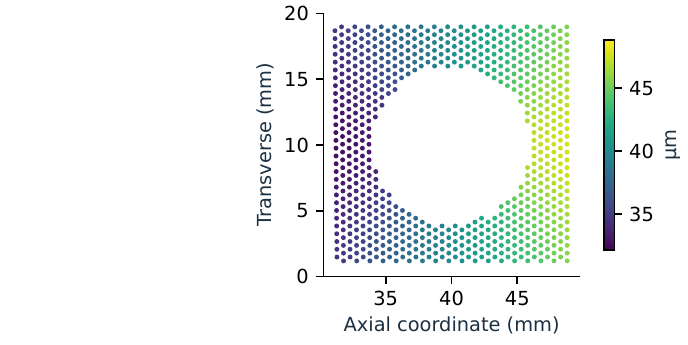}
    \caption{Predicted axial field in the withheld region.}
    \label{fig:plate-forecast}
  \end{subfigure}\hfill
  \begin{subfigure}[t]{.49\linewidth}
    \vspace{0pt}\centering
    \fig{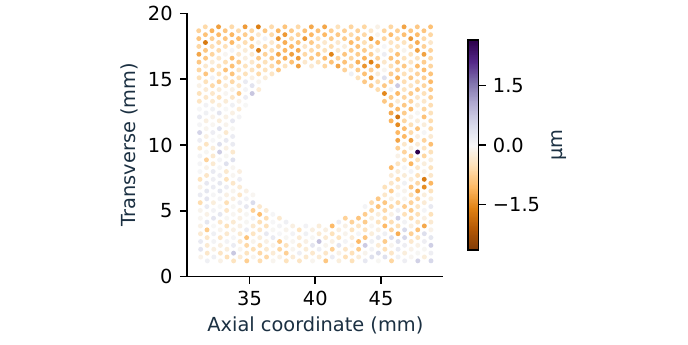}
    \caption{Prediction minus measurement.}
    \label{fig:plate-error}
  \end{subfigure}
  \caption{Retrospective spatial holdout on a perforated steel specimen under one measured tensile load. Measured and predicted displacements in the withheld region use a common colour scale. The forecast assimilates four visible slabs of the same DIC frame and fits a global modulus. Measured data adapted from Tröger et al.~\citep{troeger2024plate}, CC BY 4.0.}
  \label{fig:plate}
\end{figure}

In the pressure replay, coverage averaged over the 11 configurations was 57.3\% with joint ovalization discrepancy and 56.0\% with the simpler model. In the independent steel specimen, held-out axial RMSE changed from 1.88 to 0.625\um{} as the available spatial slabs increased from one to four under fitted nominal elasticity. Fixed 200 GPa gave 0.701\um{} after four slabs. Fig.~\ref{fig:plate}\subref{fig:plate-full} locates the central band. Fig.~\ref{fig:plate}\subref{fig:plate-measured}--\subref{fig:plate-error} compare its measured and predicted fields and show the spatial error. Prescribed noise bands covered all 717 held-out locations in the final frame, with approximately 13.3\um{} axial width. Fitted modulus is an effective value for this model and split. These controls measure spatial prediction under observed physical loading. They do not establish calibrated uncertainty across physical specimens.

\section{Discussion}
The geometry transfer distinguishes two levels of evidence. Equation~\eqref{eq:scale} proves a scale invariance under known forces and a fixed clamped geometry, and the plate finite-element solutions verify that scaling law. Operational residual equivalence is an empirical claim about noisy, regularized fits with approximate mechanics. The tubes showed almost identical residuals when the physical forecasts failed. The plate residual changed modestly relative to forecast degradation, and the equivalence interval crossed the prespecified margin. Both studies show why the visible residual is a poor measure of the size of a scale-induced forecast error. An independent reading broke the ambiguity and recovered useful predictions in both families. Its nominal penalty shows why measurement uncertainty still matters when calibration is already good.

Shared model discrepancy addresses another problem. When thickness, support or discretization changes the response across loads and views, a correlated basis can use the measurements to inform unseen error. The tube comparison shows that enriching a basis can reduce visible residual while leaving scale-driven failure intact. In both geometries, widening intervals with split calibration could achieve useful coverage for some tested groups. Under scale error, it could also require much broader intervals than those obtained with metric information. These calibration results apply to the specified synthetic populations. The plate discrepancy dictionary was designed for a known family of thickness departures and the simulations do not test arbitrary field errors.

The full finite-element rivals quantify a different limit. At fixed metric scale, the load and visibility design can leave variations in spatial stiffness that alter a reserved forecast. The risk bound is tied to the specified pair and observation law. It does not follow from the scale gauge and it says nothing about posterior mass assigned to those fields. More informative physical measurements can change this design-specific bound. Nonlinear posterior calculations and finer material meshes do not change the observation law.

The refinement comparison gives a practical criterion for extra computation. A diagnostic that predicts a change in displacement can be useful when nonlinearity in an adequately specified model dominates the local approximation error. For the concentrated high-contrast tubes, always fitting the nonlinear mean yielded better coverage at nearly the same final latency as adaptation. Adaptation reduced cumulative fitting work at the measured checkpoints. For the nominal plates, bounded corrections were frequent and Laplace was faster and better covered the tested targets. Choice of method should therefore account for the geometry, information, coverage objective and whether the budget is set by a single final fit or by repeated updates.

The study uses prepared load libraries, modest constitutive departures in the plate experiment and independent simulated metrology. The measured controls use fixed spatial holdouts under retrospective loading. The steel case is a single loaded frame and the pressure replay retains substantial undercoverage. Neither control establishes prospective forecasting across measured specimens and unseen loads. The principal cross-geometry evidence concerns the observable consequences of metric ambiguity and the measured limits of computational refinement under controlled simulation.

\section{Conclusions}
Sequential forecasts of hidden elastic displacements require physical information about scale when the camera and stiffness can compensate for one another. Controlled tube and cantilever experiments found a large loss of coverage under scale error alongside a small change in visible fit relative to the forecast error. Independent simulated metrology recovered much of the lost coverage. Under known scale, full finite-element alternatives quantified a separate observation-design limit on spatial stiffness and forecast ambiguity.

Adaptive posterior fitting matched the full-VI mean forecast score at lower latency on high-contrast tubes, with a coverage loss beyond the predefined tolerance. Its advantage over always fitting the nonlinear mean was lower cumulative fitting time, 200 versus 484 ms. On nominal plates, Laplace was fastest and had better coverage than the transferred adaptive rule. These results support using visible fit together with explicit checks of metric information and model error, and judging posterior refinement by forecast quality and the actual update budget.

\section*{Data and code availability}
The \href{https://huggingface.co/datasets/icirauqui/sequential-mechanical-inference-reproducibility/tree/v2.0.0}{version~2.0.0 reproducibility package} (\href{https://doi.org/10.57967/hf/11916}{DOI 10.57967/hf/11916}) contains the pinned software, simulation scripts, synthetic inputs and targets, retained forecasts and scores, and instructions for the tube and cantilever studies \citep{cirauqui2026sequentialrepro}. It also includes the corrected tube robustness analysis, numerical verification records and materials for the measured controls. Physical datasets remain under the original providers' terms \citep{cambridge2017,troeger2024plate}.

\setlength{\bibsep}{2pt}
\section*{Use of AI tools}
The author used OpenAI Codex to assist with manuscript revision and computational experiments, and to review and occasionally extend the author’s research code. The author reviewed and edited the resulting material, verified the reported results, and takes full responsibility for the content of this article.
\bibliographystyle{unsrtnat}
\bibliography{references}
\end{document}


\maketitle
Sections~\ref{sec:compression}--\ref{sec:limit} give the likelihood, adaptive posterior and identifiability derivations. Section~\ref{sec:records} identifies the original evidence. Section~\ref{sec:pem-confirmation} details the plate design and numerical recheck. The version~2.0.0 reproducibility package (\href{https://doi.org/10.57967/hf/11916}{DOI 10.57967/hf/11916}) provides the configurations, code, paired records and numerical checks for both geometry families and the corrected tube robustness analysis \citep{cirauqui2026sequentialrepro}. Its \href{https://huggingface.co/datasets/icirauqui/sequential-mechanical-inference-reproducibility/blob/v2.0.0/REPRODUCE.md}{execution guide} documents the archive checks, simulation, score regeneration and measured-data replay.

\section{Compressed Gaussian likelihood and joint targets}\label{sec:compression}
Condition on the calibrated load templates, amplitudes, row maps and covariances. Let $T_t$ be the row selector on flattened coefficients and write
\[
 A_t=R_t^{-1/2}a_t H_t V T_t,\qquad
 Z_t=R_t^{-1/2}[H_tB,\ a_t H_tD_{l_t}],\qquad v_t=R_t^{-1/2}y_t .
\]
Stack the rows conceptually to obtain $A,Z,v$. The update adds sufficient statistics
\[
 S=A^\top A,\quad b_v=A^\top v,\quad F=A^\top Z,\quad
 M=I+Z^\top Z,\quad k=Z^\top v,\quad u=v^\top v.
\]
In implementation $S$ is block diagonal, with one block per distinct load template. The $I$ is added once. With coefficient vector $c$, completing the square gives
\begin{align*}
 \delta(c)&=u-2b_v^\top c+c^\top Sc-(k-F^\top c)^\top M^{-1}(k-F^\top c),\\
 -2\log p(y\mid c)&=\delta(c)+\log\det M+\sum_t \log\det R_t+\#(v)\log(2\pi),\\
 \eta\mid c,y&\sim\N\big(M^{-1}(k-F^\top c),M^{-1}\big).
\end{align*}
The precision $Q=S-FM^{-1}F^\top=A^\top (I+ZZ^\top)^{-1} A$ is positive semidefinite and the score is $h=b_v-FM^{-1}k$. Reference coefficients and load-scaled mechanical modes enter the same nuisance vector $\eta$. The Schur expression implicitly includes correlations across packets. The conditional noise $R_t$ can be dense within each packet. The model requires conditional independence between packets after shared coefficients, or an explicit additional state for persistent errors.

For a mechanical target $\tau(c,\eta)=P c+T\eta$, the conditional mean is $(P-TM^{-1}F^\top)c+TM^{-1}k$. Exact conditional covariance is $TM^{-1}T^\top$. Integrating $c$ adds $\operatorname{Cov}_{x\mid y}[(P-TM^{-1}F^\top)c(x)]$ by the law of total covariance. A new noisy measurement adds its own independent covariance. A scale term associated with the camera adds only to the observed coordinates when the target is a physical response. The retained statistics occupy $O(n_\ell r^2+n_\ell rb+b^2)$ numbers for $n_\ell$ force templates, $r$ reduced degrees of freedom and $b$ nuisance modes. The assembled $Q$ may be dense in load and coefficient indices. This memory analysis does not include the stored Galerkin blocks, posterior factors or any retained outputs. An accumulation update depends on the incoming packet size. Independent scalar noise allows row-wise whitening, and a dense within-packet covariance requires an additional factorization. A fixed-dimensional state does not imply runtime independent of all design parameters.

For a discrete error scale $s$, fit $x_s$ by MAP with its branch-specific $M_s$ and $Q_s$. Approximating the fixed branch evidence by Gauss--Newton Laplace gives, up to constants shared by branches,
\[
 \log \widehat p(y\mid s)=
 -\tfrac12\big[\delta_s(c(x_s))+\|x_s\|^2+\log\det M_s+
       \log\det(I+J_s^\top Q_sJ_s)\big].
\]
This is exact in the affine case. Missing the first determinant incorrectly rewards flexibility in nuisance modes. Missing the second determinant misprices material concentration. To form the enriched dictionary, write $E_{ij}$ for the assembled paired residual across all loads and rows for state $i$. The ten retained right singular vectors of $E$ have prior scale $\sigma_j/\sqrt{16}$. The approximation represents a second moment about zero. It avoids asserting a known sign for a simulated model discrepancy. Different dictionary scales must be fit with the same physical force and measurement noise.

\section{Mechanics, variational checks and selective resolution}\label{sec:approx}
The graph prior is $L=\kappa(I+\lambda\mathcal L)^{-1}$, with $\kappa$ chosen to match the mean marginal variance. The operator $\mathcal L$ is the ordinary symmetric adjacency Laplacian. Let $K_V(x)=V^\top K(x)V$. Differentiating the reduced equilibrium from Eq.~(1) of the main paper gives
\[
 Dc_l[x]\,v=-K_V(x)^{-1}\left(\sum_j e^{(Lx)_j}(Lv)_j V^\top K_jV\right)c_l(x).
\]
For cotangent $w_l$, the adjoint solves $K_V^\top a_l=w_l$ and contracts $-a_l^\top (V^\top K_jV)c_l$ with $e^{(Lx)_j}L$. Positive definiteness holds if all free mechanisms are constrained in the full mesh and the trial basis has independent columns. In the sketched energy basis, the nominal force responses are retained, after which one power iteration in the energy inner product and a compressed singular-value factorization find the higher-energy response corrections. The log-modulus transformation prevents negative stiffness weights. Very large contrast can still degrade conditioning and amplify mechanical approximation error.

Let $\Pi(x)=-\|x\|^2/2+\ell(x)$ and let $s_0=\nabla\Pi(x_0)$. For $\Delta=Sz$, subtracting the local Gaussian log density yields $\Pi(x_0+\Delta)-\log q_0(x_0+\Delta)=s_0^\top\Delta+\ell-\ell_{\rm lin}+\mathrm{const}$. The linear score matters if a numerical solve stops before stationarity. For mean $\mu$ at fixed $\Sigma$, the pathwise derivative of $\mathbb E_{\N(\mu,\Sigma)}\Pi$ is $\mathbb E\nabla\Pi$. The variational entropy does not depend on $\mu$. The score from the linearized mechanics has exact expectation $s_0$ at $\mu=x_0$. Subtracting that score on each antithetic probe and adding its expectation leaves only the nonlinear adjoint remainder to estimate. The main-paper defect arises by applying the inverse quadratic precision $\Sigma$ to the estimated gradient. A unit limit on $\|S^\top g\|$ limits the preconditioned mean step under the local covariance. There is no global convergence or posterior coverage guarantee for that deterministic one-step move.

The frozen routing rule uses 16 probes. For a target defect at most 0.35, keep Laplace if its fit converged. With a larger defect, a bounded step uses the observed local information. Fixed-covariance mean VI is reserved for defects above 0.85 when effective likelihood dimension is at least $0.37d$. Full VI instead fits all diagonal variances in the information frame at $d=64$. The conditional VI baseline fits a small covariance in dominant observed directions and integrates its Gaussian complement. Antithetic fit probes and forecast draws use distinct seeds. The end-to-end GPU qualification keeps the larger fixed-covariance objective, stiffness blocks and batched samples on the device, and transfers one scalar-plus-gradient per optimizer call. The host computes new sufficient statistics and forecasts. A smaller p95 fit time alone is not an end-to-end speedup.

For selective material resolution, use orthogonal frames $U,W$ for active and inactive prior coordinates. Given anchor $x_a$, retain $W^\top x_a$ in the nonlinear mechanics call and approximate the inactive response by the affine term $J_a W(b-W^\top x_a)$ with $b=W^\top x$. Adding this nuisance design to Eq.~(2) integrates $b$ exactly for that conditional approximation. A low-dimensional Gauss--Newton Laplace fit supplies the active law, and $b$ is sampled from its conditional. For affine forward mechanics the complete distribution is exactly the full Gaussian up to numerical optimization and draw moments for every admissible rank. A motion direction can be weak in the observed Hessian but important at a new load. The goal variant reserves up to two such directions and completes the frame with the dominant eigenvectors of the observed information projected orthogonal to them. The independent follow-up compares a fixed nominal anchor against a refreshed one initialized from its own previous posterior. The separation of the two computational costs matters.

\section{Observable combinations and two-point risk}\label{sec:limit}
Marginalizing shared error decreases the local material information by $J^\top FM^{-1}F^\top J$. This is positive semidefinite, including when the directions correspond to geometric effects almost parallel to material sensitivities. Without further constraints on the nuisance, a direction that causes the same observation change as a nuisance mode cannot be distinguished by the observations alone. Proper priors can still lead to posterior concentration around a preferred member of an equivalence class.

In fully clamped homogeneous scaling, $K(x+k L^{-1}{\bf 1})=e^k K(x)$, and linear loads scale accordingly. If the camera gain $s$ is unknown while the force is fixed, then $K\mapsto e^k K$ and $s\mapsto e^k s$ give exactly the same displacements in camera units, with a different physical deformation. An unknown force gain can also trade against modulus. A spring term with known stiffness breaks the exact global scaling invariance in general, while a near-gauge can remain. Model-based prior pressure regularization is neither an independent metric observation nor a force calibration.

For two full-FEM rivals with conditional observed means differing by $d_y$ and common covariance $\Gamma=R+Z_{\rm raw}Z_{\rm raw}^\top$, where $R=\operatorname{blockdiag}(R_t)$ and $Z_{\rm raw}=R^{1/2}Z$ is the \emph{unwhitened} shared-mode design, denote $\delta=\sqrt{d_y^\top\Gamma^{-1} d_y}$. Whitening and projecting onto the mean difference reduce comparison to one Gaussian coordinate. The total variation distance is $2\Phi(\delta/2)-1$. Under equal prior probability for the two alternatives, their observation densities overlap in mass $1-\mathrm{TV}$. For any estimator of a scalar target, the sum of its absolute deviations from the two target values is at least their separation $\Delta$. Integrating the losses over the pointwise common density gives worst-case absolute risk at least $\Delta(1-\mathrm{TV})/2$ for this pair \citep{yu1997}. The result does not require an approximation to the forward mechanics. Its relevance depends on the specified two alternatives, the independent conditional sensor law and the actual observation design. In the audit the pair is selected from a finite amplitude schedule in a weak, goal-sensitive direction and verified by full solves. The bound concerns independent repeats with the identified pair and realized design held fixed. It does not characterize risk conditional on the original observed values used to construct the pair.

\section{Numerical and physical evidence}\label{sec:records}
\begin{center}
\small
\begin{tabular}{lrrl}
\toprule
Population & Geometries & Cases & Main comparison\\
\midrule
Posterior fitting &64&64& Adaptive fitting and fixed backends\\
Calibration &40&200& Five regimes generated, one used per geometry\\
Discrepancy confirmation &40&200& Five mechanical and measurement regimes\\
Resolution &20&60& Paired 128, 256 and 512 regions\\
Acquisition &28&56& Two regimes with clear and blocked views\\
Resolution follow-up &16&32& Matched and mixed, 512 regions\\
\midrule
Total &208&612& Disjoint geometry populations\\
\bottomrule
\end{tabular}
\end{center}
Cases are geometry--material dimension--mechanism combinations. The clear and occluded acquisition conditions reuse the same cases. The published evidence includes the 200 calibration candidates, of which 40 enter the split calibration. Eight high-contrast compute geometries supply 24 device fits over three checkpoints. The ten HMC references and 20 full-FEM rivals also reuse members of the listed cohorts. The geometry clusters are the units for 10,000-draw paired bootstrap intervals. The oracle diagnostic takes the best realized score among fixed fitted backends. This oracle is never a policy input. Numerical tests check derivatives and adjoints, affine Gaussian recovery, scale evidence, discrepancy moments and the calibration-required state. Use \texttt{python reproduce.py verify} for archived summaries and \texttt{python reproduce.py smoke --output smoke-run} for two fresh simulations with independent forecast scoring.

\paragraph{Ranking and calibration.}
All acquisition policies use the same attempted-action budget. A balanced cycle attempts view/load pairs in a fixed order. The fixed goal policy ranks the candidates at the nominal design and uses a feasible fallback. Visibility-aware replanning recomputes the ranking from the current feasibility mask at nominal material. Nonlinear replanning also updates the tangent from the observed stream. We report forecast scores at the specified attempt checkpoints, including failed observations. Under an affine model, $C_{qa}$ and $S_a$ depend on the action history and noise rather than the realized displacements. This permits strong fixed rankings.

For a material or measurement policy, define $m_{ij}$, $s_{ij}$ and $z_{ij}$ as the predictive mean, standard deviation and hidden reference for target $j$ of calibration geometry $i$. The calibration score is $\max_j |z_{ij}-m_{ij}|/\max(s_{ij},10^{-6}\,\mathrm{mm})$. In the calibration cohort one of the five generated cases is selected per geometry using a fixed random seed. The rank $\lceil(n+1)\,0.90\rceil$ from the $n$ selected scores sets the scale of symmetric bands for both goals. This choice addresses simultaneous target coverage for an exchangeable mixture under the usual split conformal condition. The manuscript also reports empirical marginal coverage within each shift. Fewer than nine geometries precluded 90\% calibration in the high-scale subgroup, so the global calibration was used for that subgroup.

The graph prior supplies spatial correlation while representing independent prior coordinates. The effective rank varies with tested force and visibility. In the 512-region confirmation, only 18/20 full-space Laplace fits reported optimizer convergence at the final checkpoint. All finite results remain in the denominator. Conditional fits converged numerically while degrading hidden prediction, demonstrating that convergence and physical predictability are different. On the nonlinear mean routing test, the evaluator-only high-contrast final oracle attained 0.044\um{} mean CRPS (see the archived unrounded result).

The S235 perforated tension specimen \citep{troeger2024plate,anton2025plate} is modelled in plane stress using independently subdivided constant-strain triangles. Its traction is 106.26 MPa and thickness 3.05 mm. The split is fixed in metric coordinates. At Poisson ratio 0.29, modulus scaling permits 4097-node quadrature with prior centre 200 GPa and log-standard deviation 0.25. Optional shared modes represent a zero-resultant traction gradient, a Poisson-ratio change and a small reference rotation. The axial and lateral DIC noise scales, 4 and 1.7\um{}, are model assumptions. Coverage is the fraction of held-out same-frame measurements inside the bands.
The measured tube test \citep{cambridge2017,gregory2021} fits a global compliance using two visible pressure states in each of eleven configurations. The subsequent 46 states supply 368 held-out three-component marker targets. The alternative discrepancy adds sine and cosine quadrupolar ovalization modes, with linear and quadratic pressure dependence and prior standard deviations of 0.35 and 0.20 mm at 25 mbar. Coverage averages the fraction of finite scalar components inside nominal 90\% intervals, weighting each configuration equally. The configurations share geometry families and pressure loading. Raw and reconstructed data remain under CC BY-NC 4.0.

\section{Cantilever confirmation and numerical recheck}\label{sec:pem-confirmation}
The frozen protocol, configuration embedded in the source, per-specimen records and reproducibility audits are included in the public package. The separate protocol erratum gives the correct inference mesh count of 400 triangles. The exposed development geometries use seeds 461000--461007. An initial evaluation was set aside because the forecast integrator paired two separately scrambled Sobol arrays in index order. This coupled independent material and nuisance draws, with a maximum absolute coordinate correlation of 0.924 among the standardized probes. After testing the correction on the development population, we froze a new disjoint calibration cohort (461400--461439) and confirmation cohort (461500--461547). Both use the same physical generator and the original assessment gates. The corrected protocol independently permutes the 1024 nuisance and scale draws for each specimen before pairing them with material forecasts. No prior, solver or adaptive routing threshold was changed.

\paragraph{Geometry and loads}
The rectangular plate has independent uniform length (100--135 mm), height (27--36 mm) and nominal thickness (2.35--3.05 mm). Both displacement components vanish at the left edge. The remaining boundaries are traction free except on the specified loaded segment. A triangular traction envelope on the normalized span $x/L$ has centre $c$ and support $[c-w,c+w]$. Its resultant is fixed in newtons and is independent of scale and mesh resolution. The plate model assumes small planar displacements and plane stress. Loads, in their index order, are
\begin{center}
\small
\begin{tabular}{crrrr}
\toprule
Load & Edge & $c$ & $w$ & Resultant $(F_x,F_y)$ (N)\\
\midrule
1 & upper & 0.45 & 0.09 & $(0,-5)$\\
2 & lower & 0.65 & 0.09 & $(0,5)$\\
3 & upper & 0.78 & 0.09 & $(3,-5)$\\
4 & lower & 0.89 & 0.08 & $(-3,-6)$\\
5 & upper & 0.91 & 0.07 & $(0,7)$\\
6 & lower & 0.87 & 0.09 & $(4,-8)$\\
\bottomrule
\end{tabular}
\end{center}
Packets visit loads $1,3,2,4,3,1,4,2$. In each packet a fresh mask observes 12 of 24 candidate sites without replacement. Sites are the Cartesian product of $x/L\in\{0.15,0.25,0.35,0.45,0.55,0.65\}$ and $y/H\in\{0.2,0.4,0.6,0.8\}$. Targets are the two arithmetic averages of vertical displacement under loads 5 and 6 over $x/L\in\{0.75,0.80,0.85,0.90,0.95\}$ and $y/H\in\{0.25,0.50,0.75\}$. Masks and errors are paired by specimen across all interventions.

\paragraph{Reference and inference mechanics}
The generator assigns log moduli on a $4\times2$ grid by a graph square root with marginal standard deviation 1.0 and graph weight 0.10 applied to independent uniform coordinates of unit variance. Baseline Young modulus is 72 GPa and Poisson ratio is 0.28. For additional mechanical error, the reference Poisson ratio changes by $0.06b$. The reference thickness is multiplied by
\[
 1+b\{0.21\sin(2\pi x/L)(0.4+y/H)+0.08(2y/H-1)\}.
\]
Here $b$ has equally likely signs and uniform magnitude in $[0.75,1.20]$. Thickness and regional elastic constants enter the two-by-two Gaussian quadrature of each bilinear quadrilateral. Meshes in all regimes have $192\times96$ elements. The coarse inference mesh is a $20\times10$ rectangle grid split into 400 constant-strain triangles with a fixed diagonal. The identical physical loads are integrated with two-point quadrature on each intersection of an edge interval with the linear traction pieces. Motion at evaluation sites uses the reference element shape functions.

The prepared inference basis uses 24 left singular vectors of normalized snapshots from nominal load responses and their eight regional log-modulus derivatives. The graph prior for apparent log modulus has average marginal standard deviation 0.75 and graph weight 0.25. The model uses the nominal surveyed geometry, constant thickness and fixed Poisson ratio. Its three discrepancy fields arise from first-order thickness perturbations, proportional to $0.15\sin(2\pi x/L)(0.4+y/H)$, $0.07(2y/H-1)$ and $0.09\cos(2\pi x/L)$, in the nominal constant-strain model. Each perturbation is propagated under all six loads with the same standardized Gaussian coefficient. The first two modes resemble the generator's thickness family, but the estimator receives no paired true field, shift sign, shift magnitude or changed Poisson ratio. There is no additive registration mode in the plate model.

\paragraph{Scale transport and interval gates}
The true scale is $s=1$ or $\log(s)=\pm\log(1.40)$, with random sign per specimen. Camera noise has 0.075 standard deviation in nominal camera-micrometre units at each scalar reading. In the assumed model with fixed shape and absolute loads, the coordinate substitution $m_{\mathrm{app}}=m-\log(s)\mathbf1$ leaves the entire nonlinear camera response expressible through $m_{\mathrm{app}}$. With apparent discrepancy in the same units, the likelihood contains no $s$. For a flat log-scale prior and independent reading $\zeta\sim\N(\log(s),\sigma_s^2)$, the conditional law of $\log(s)$ is $\N(\zeta,\sigma_s^2)$ and independent of the apparent posterior. Draw $q_{\rm phys}=q_{\rm app}\exp(-\log(s))$. Without a reading we use the nominal conversion. The tested $\sigma_s$ values are 0.005, 0.018 and 0.050. They represent simulated relative scale uncertainty, with 0.018 transferred from the tubular protocol.

By construction, any change in fitted normalized visible residual on moving from the nominal to the scale-error regime reflects the finite noisy data, regularized inference and approximate mechanics rather than a failure of the full reference scaling law. Within one regime, adding the independent reading leaves the fitted residual unchanged. We required the paired interval for the change under isolated scale error to lie wholly in $[-0.10,0.10]$. This gate failed. The forecast degradation gate required a CRPS increase of at least 0.10\um{} at the paired lower limit. For both scale-error regimes, the primary reading passed the requirements of at least 0.10\um{} CRPS recovery and at least 20 percentage points of raw marginal coverage recovery at the corresponding lower confidence limits.

For split calibration, the score for each scalar target is its error about the forecast median divided by the corresponding 90\% posterior half-width. Calibration uses the 37th ordered score among 40 specimens separately by regime and reading. The joint score takes the maximum of both scores for each specimen before ranking. These bands address different coverage targets. Equivalence and recovery use a paired nonparametric bootstrap over specimens with 10,000 resamples. The four posterior comparisons use every nominal confirmation specimen and the same checkpoints and warm starts. The 90\% raw band, 0.02\um{} CRPS tolerance and five-percentage-point coverage tolerance apply to the final checkpoint. The adaptive p95 target against full VI is a reduction of at least 30\%. Against always fitting the nonlinear mean the target is at least 20\% lower mean cumulative fit time.

\paragraph{Reference verification}
All 48 specimens passed the residual and mesh screens before interpretation. The maximum relative free-degree equilibrium residual was $1.72\times10^{-9}$ and the largest target change from $96\times48$ to $192\times96$ was 0.03494\um{}. Clean repetitions at seeds 461500, 461519 and 461547 included $24\times12$, $48\times24$, $96\times48$, $192\times96$ and $384\times192$ meshes. The maxima across both targets and both mechanical regimes for the four successive refinements were 0.13729, 0.03983, 0.01183 and 0.00361\um{}. Evaluating the visible and held-out readouts after multiplying modulus and camera gain by 1.40 preserved the camera displacement to $5.85\times10^{-9}$\um{} in full mechanics and $2.49\times10^{-14}$\um{} in the reduced model. The three repeated forecasts, decisions and physical targets reproduced their unrounded arrays on the station. An independent pairwise formula reproduced the primary CRPS and raw coverage from saved material and metrology forecast draws.

\paragraph{Numerical route and verification}
The plate tables use Python 3.12.13, NumPy 2.2.6 and SciPy 1.16.1 on Linux x86-64 with the Haswell kernels for both loaded OpenBLAS libraries and one thread per worker. The reviewer instructions fix that route and check the loaded libraries. With identical sealed inputs, other routes change small time-independent quantities in assembling and fitting the reduced model. In particular, the signs of eigenvectors used to transform finite Sobol point sets can change even when the local covariance is essentially the same. These changes can affect the computed forecast quantiles and adaptive diagnostics. Separate controls record changes in convergence and routing. The calibration and evaluation sequence, including rank 37 and the five-point coverage margin, is identical across replays. The primary marginal counts under scale-only and combined errors were 89/96 and 88/96 with the reading and zero without it in the reference and independent replay. The joint coverage count after combined-error calibration was 46/48 in the reference and 48/48 in the reported independent replay. The numerical audit and the portable reporting command distinguish such changes from the strict reference comparison.

\paragraph{Tubular reintegration}
The original public release paired forecast draws with separately scrambled nuisance draws. Rechecking the frozen tubular calibration and robustness banks crossed each material sample with a separate 32-point Gaussian quadrature projected onto the two targets, and integrated the mean of the shared error exactly. Input samples, MAP fits, scale readings and the original calibration split were preserved. The scale-only residuals and the no-reading collapse to zero coverage were unchanged. The original nominal and scale-with-reading counts of 71/80 and 71/80 became 71/80 and 69/80. Combined-error coverage without and with the reading changed from 35.0\% and 77.5\% to 36.25\% and 77.5\%. The independent 64-region nominal computation cohorts have no shared mechanical forecast dictionary, so their goal integration does not contain the affected operation. The prior public release remains immutable.

\begingroup
\small
\setlength{\bibsep}{1pt}
\bibliographystyle{unsrtnat}
\bibliography{references}
\endgroup